\documentclass[final,3p,times,authoryear]{elsarticle}
\usepackage[T1]{fontenc}
\usepackage{amsmath,amssymb,graphicx,booktabs,placeins,float,microtype}
\usepackage[hidelinks]{hyperref}
\journal{International Journal of Multiphase Flow}
\biboptions{sort}
\begin{document}
\begin{frontmatter}
\title{Surface elasticity and backflow in foam transport through a constriction}
\author{Shintaro Matsushita\corref{corresponding}}
\ead{matsushita.s.90b7@m.isct.ac.jp}
\author{Tetsuya Suekane}
\address{Department of Mechanical Engineering, School of Engineering, Institute of Science Tokyo, 2-12-1 Ookayama, Meguro-ku, Tokyo 152-8550, Japan}
\cortext[corresponding]{Corresponding author.}

\begin{abstract}
At the same pressure drop, a foam with higher surface elasticity took longer to deliver a small volume through a constriction but less time to deliver twice that volume. We coupled a conservative $N$-phase field method to advection and diffusion of insoluble surfactant on each moving, deforming bubble. We followed 130 bubbles from rest in a two-dimensional channel with a throat 1.43 nominal bubble diameters wide. The two fluids had equal densities and viscosities. We fixed the initial gas area fraction at 0.80 and matched the initial surface tension. For nominal diameter $d_0$, increasing the elasticity parameter from 0.05 to 0.60 delayed delivery of a net area of $6.25d_0^2$ by 16\% and 5\% on the medium and fine grids, respectively. Delivery of twice that area took 29\% and 18\% less time. At high elasticity, Marangoni stress approximately doubled the time to the first reversal of the cross-sectionally integrated mixture flux. While the control without this stress underwent its first episode of backflow, the flow with Marangoni stress remained forward. On both grids, the kinetic energy of velocity deviations from the section-mean axial flow, averaged over this interval, was 77\% lower than in the control. Over 90 convective time units, higher elasticity increased net transport by 60\% on the medium grid and 51\% on the fine grid. More fluid moved downstream on both grids, even though more also returned upstream on the fine grid.
\end{abstract}
\end{frontmatter}

\section{Introduction}

As a foam passes through a constriction, neighbouring bubbles elongate side by side and spread out again beyond the throat. Even under a constant pressure drop, the flux can fall or reverse as the bubbles rearrange. In a pressure-driven process, the time needed to displace a prescribed volume therefore depends on how the flux evolves as successive groups of bubbles enter the constriction. For a process of fixed duration, the relevant quantity is the volume that has passed downstream less the volume that has returned.

In foam-assisted displacement through porous media, gas mobility depends in part on whether bubbles pass through pore throats or become trapped. In microfluidic experiments with carbon dioxide foam, increasing the gas fraction of the injected mixture increased gas trapping and reduced the mean foam velocity \citep{MoradpourTsai2025}. A single constriction isolates the passage of neighbouring bubbles through a narrow opening. Experiments in planar constrictions have mapped velocity, bubble deformation and neighbour exchanges \citep{Dollet2010,BadveBarigou2020}. Measurements also show how the length and rounding of a constriction affect bubble elongation \citep{Jones2011}. Three-dimensional imaging reveals the displacements and deformations of individual bubbles as they pass through a hopper \citep{Schott2023}. At a pore throat a neighbouring bubble can even induce pinch-off \citep{LiontasEtAl2013}. Pore-scale simulations have followed bubble splitting and oscillations and evaluated the apparent viscosity of foam under quasi-steady conditions \citep{MaEtAl2026}.

Upstream motion in a foam occurs on several scales. In vertical foam flow through a sudden contraction, \citet{DeshpandeBarigou2001} observed liquid draining against the rising foam and recirculation upstream of the contraction. Here we use \emph{backflow} for an interval in which the flux of the entire mixture integrated across the open section is negative. Liquid and bubbles can move upstream in part of a section while this integral remains positive.

An insoluble surfactant gives the bubble surface an elasticity because a change in local area alters the concentration and hence the surface tension. Variations in tension modify the normal capillary stress and exert a tangential Marangoni stress. In a train of films moving through a tube, \citet{Emile2009} identified a regime in which wall friction was more sensitive to liquid fraction than to surface elasticity. In extensional flow, Marangoni stresses affect the deformation of a single drop \citep{StoneLeal1990}. In a two-dimensional foam, surface elasticity and surface viscosity enter the relaxation time for four bubbles to exchange neighbours \citep{DurandStone2006}. In a constriction model with one bubble tethered to a wall by a film, redistribution of surfactant along the film inhibited detachment \citep{Vitasari2020}. Surfactant can also change the cross-channel distribution of bubbles in turbulent flow \citep{Lu2017}. For a concentrated emulsion forced through a periodic array of spheres, \citet{ZinchenkoEtAl2022} found that Marangoni stresses reduced the mean migration speed of the drops. The effect of surface elasticity on net transport during startup also depends on the occurrence and duration of flow reversals, which cannot be inferred from the mean migration speed alone.

Predicting this response requires the surface concentration on a moving, stretching interface. The transport equation balances advection, surface dilation and diffusion along the interface \citep{Stone1990}. In an axisymmetric volume-of-fluid method, \citet{JamesLowengrub2004} reconstructed the interface and conserved the amount of insoluble surfactant as the surface moved. Front tracking also permits surfactant to be transported on a moving mesh and exchanged with the bulk when it is soluble \citep{MuradogluTryggvason2008}. A diffuse-interface alternative represents the amount per unit volume as the surface concentration multiplied by a regularised surface delta function, so that the transport equation can be solved on the fluid grid \citep{Teigen2011}. Within this approach, \citet{Jain2024} made the transport of the interfacial scalar consistent with that of the phase fraction, which confines insoluble surfactant to the numerical interface and preserves non-negative concentrations under the stated discretisation conditions. \citet{Jain2027} extended the formulation to soluble surfactants by coupling surface and bulk transport through adsorption and desorption, and applied it to drop-laden turbulence.

When the surface diffusivity is small, numerical spreading normal to the interface can distort the concentration gradients that determine Marangoni stresses. Our two-phase formulation controls the normal concentration profile independently of the physical surface diffusivity \citep{YamashitaEtAl2024}. We subsequently used gradients of the surface concentration \citep{Hu2021} and selected the width of the regularised surface delta independently of the phase-field thickness \citep{YamashitaEtAl2026}. In a foam, the bands carrying surfactant on two neighbouring bubbles can overlap across a liquid film.

\citet{PalssonTornberg2020} resolved close interactions between surfactant-covered drops in confined Stokes flow and simulated 15 deformable drops in a periodic channel containing an obstacle. On a fixed grid, multilayer volume-of-fluid and coupled level-set/volume-of-fluid methods can retain distinct bubble interfaces at small separations \citep{Karnakov2022,Fukuda2026}. The conservative $N$-phase model of \citet{MirjaliliMani2024} provides a phase fraction for each constituent and a capillary force for each pair of phases. Multifluid phase-field models have also been used for surfactant transport on interfaces meeting at triple junctions \citep{DunbarEtAl2019}. Here, the two sides of a thin liquid film belong to separate, non-coalescing bubbles. When their diffuse interfaces occupy the same cell, the total amount of surfactant in that cell supplies only one constraint on the two surface concentrations. A tension difference from one bubble to the other is physically distinct from a tension gradient along either surface. Computing the Marangoni stress requires preserving that distinction as the bubbles deform and change neighbours.

We couple a separate balance of insoluble surfactant on each bubble to a conservative $N$-phase field method. We test whether the method retains the surfactant carried by each interface during translation of 100 bubbles and during close interaction of two deforming bubbles. We then follow a dense packing of 130 bubbles from rest at a constant pressure drop. At fixed initial surface tension, we vary surface elasticity and measure the time to deliver a prescribed amount of the mixture. A second comparison at high elasticity isolates the effect of including tangential stress while retaining surfactant transport and the concentration dependence of the normal force. We relate the first reversal to the distribution of motion within the foam and separate the contributions of forward and reverse flow to net transport over a fixed time.

\section{Flow configuration and governing equations}

\subsection{Constant drive and matched initial tension}

\begin{figure}[tbp]
\centering
\includegraphics[width=.87\linewidth]{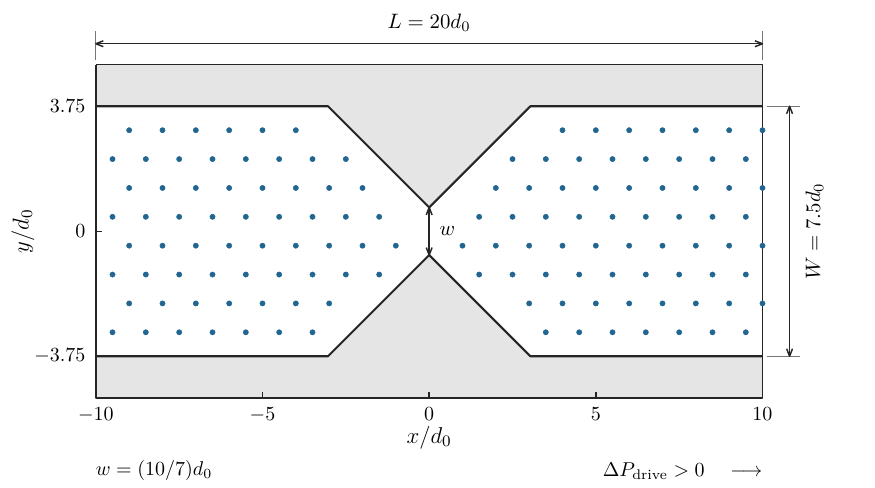}
\caption{One period of the constricted channel. Dots mark the positions used to initialise the 130 bubbles and shading indicates the solid walls.}\label{fig:1}
\end{figure}

We follow 130 bubbles in one period of a two-dimensional constricted channel (figure~\ref{fig:1}). Let $d_0$ denote the nominal bubble diameter, $L=20d_0$ the streamwise period, $W=7.5d_0$ the full width of the straight sections and $w=(10/7)d_0$ the full throat width. The computational box is $[-L/2,L/2]\times[-5d_0,5d_0]$, with the throat at $x=0$. The stationary walls follow $y=\pm\min(W/2,w/2+|x|)$, giving a $45^\circ$ contraction and expansion. The confinement ratio $\chi=d_0/w=0.70$ makes the throat narrower than two nominal bubble diameters. Bubbles that approach abreast must therefore deform or rearrange to pass. We consider three cases on each of two grids. All start from rest with the same staggered array of 130 bubble seeds. We adjust the common radius parameter $R_0$ on each grid to obtain an initial gas area fraction of 0.80 in the fluid region. The initial packing relaxes as the pressure difference drives the flow.

In computational units $d_0=0.4$, $L=8$, $W=3$ and $w=4/7$. Both materials have density $\rho_0=1$ and dynamic viscosity $\mu=0.1$. Matching these properties isolates the response to interfacial stresses from effects of a density or viscosity contrast. Streamwise periodicity keeps the same bubbles in the calculation. A uniform streamwise acceleration $g_x=0.525$ imposes a pressure difference $\Delta P_{\rm drive}=\rho_0g_x L=4.2$ per period while the solved pressure field remains periodic. With the same initial tension $\sigma_i=1$ in all three cases, the dimensionless drive is $\Pi=\Delta P_{\rm drive} w/\sigma_i=2.4$. Holding the drive fixed allows the mixture flux to respond to the changing interface configuration and to reverse.

We use $d_0$ as the length scale because it sets both the confinement ratio and the diffusion time along a bubble. A fixed reference speed $U=3$, common to all cases, defines the dimensionless time $\tau=tU/d_0$. A star denotes a quantity scaled with $d_0$, $U$ and $\rho_0$. The Reynolds, Weber and capillary numbers are $Re=\rho_0Ud_0/\mu=12$, $We=\rho_0U^2d_0/\sigma_i=3.6$ and $Ca=\mu U/\sigma_i=0.3$. The surface Péclet number is $Pe_s=Ud_0/D_s=100$.

\subsection{Phase fluxes and the identity of neighbouring interfaces}

The flow contains two materials. We give each of the 130 bubbles of the dispersed material its own phase index $p$ so that its interface and surfactant can be followed through rearrangements. We call the initially labelled bubble the parent. The carrier fraction $\phi_0$ and all bubble fractions $\phi_p$ sum to unity and share one velocity $\boldsymbol u$. In the conservative $N$-phase formulation of \citet{MirjaliliMani2024} the pairwise sharpening flux is antisymmetric in the two phase labels. We use

\begin{equation}\partial_t\phi_p+\nabla\cdot(\phi_p\boldsymbol u)=\nabla\cdot\boldsymbol r_p,\qquad \boldsymbol r_p=\gamma\left[\epsilon\nabla\phi_p-\sum_{q\ne p}\phi_p\phi_q\boldsymbol n_{pq}\right].\end{equation}

Here $\alpha_{pq}=\phi_p/(\phi_p+\phi_q)$ and $\boldsymbol n_{pq}=\nabla\alpha_{pq}/|\nabla\alpha_{pq}|$, with small denominators regularised. In the channel runs $\epsilon=\Delta x$ and $\gamma=1.1u_{\max}$, where $u_{\max}$ is the maximum cell-centred speed at the start of each time step. The pair normal describes the interface between two fractions. A second normal, introduced below, belongs to a single parent and is used to transport its surfactant. This distinction matters in a film across which the two interfaces can have different coverages.

Allocating a phase fraction, surfactant density and level-set field for every bubble over the entire mesh makes the storage of these fields proportional to the number of bubbles times the number of cells. Ordered active parameter tracking (OAPT) allows bubbles with disjoint local supports to share a storage layer \citep{SitompulEtAl2022}. Local updates can then operate on the occupied layers. At each reassignment we move the three fields together with their bubble identifier and reconstruct the normal and concentration. We check the assignment every five steps so that overlapping supports of neighbouring bubbles remain distinct. The 100-bubble translation test below uses 21 layers including the carrier. For the dense constriction cases we allowed 131 layers for 130 bubbles and the carrier. Different bubbles cannot coalesce in this model. If one contour splits, both components retain the same identifier and surfactant inventory.

\subsection{Insoluble surfactant and the two interfacial forces}

The physical surface concentration $\Gamma_p$ is an amount per unit interfacial area. Its surface integral gives the amount on bubble $p$. In the sharp-interface balance, local changes in surface area concentrate or dilute an insoluble surfactant \citep{Stone1990}. We advance instead an interfacial inventory per unit fluid volume, $q_p$, concentrated in a thin band around that bubble. In a sharp-interface description $q_p=\Gamma_p\delta_{S_p}$, so integrating $q_p$ over the fluid gives the surface integral of $\Gamma_p$ (per unit depth in two dimensions). On the mesh a regularised surface delta supplies the interfacial area per unit volume. In the accurate conservative diffuse-interface (ACDI) method, the distance-like variable in the phase flux follows algebraically from the phase fraction $\phi$ by inverting its equilibrium hyperbolic-tangent profile, $\epsilon\ln[\phi/(1-\phi)]$ away from the pure phases \citep{Jain2022}. This transformation requires only the local phase fraction. Here the conservative $N$-phase flux advances the bubble fractions. For surfactant transport we use the construction from our earlier two-phase study \citep{YamashitaEtAl2026}. We advect an auxiliary level-set field $\psi_p$ for each bubble, positive inside. Its zero contour follows the bubble surface, and its gradient gives the normal used for surfactant transport and tangential stress. From this field we construct the transport profile, surface delta and surface concentration as follows.

\begin{equation}\widehat\phi_p=\frac{1+\tanh[\psi_p/(2\widehat\epsilon)]}{2},\qquad \widehat\delta_p=\frac{\widehat\phi_p(1-\widehat\phi_p)}{\widehat\epsilon},\qquad \Gamma_p=\frac{q_p}{\widehat\delta_p+\alpha_\delta}.\end{equation}

The width $4\widehat\epsilon$ of the surfactant band can be set independently of the phase-field width $4\epsilon$. In all six constriction runs we set both widths to $4\Delta x$ and use $\alpha_\delta=10^{-5}$ in computational inverse-length units ($\alpha_\delta d_0=4\times10^{-6}$). If two bands occupy the same cell, that cell contains two inventories, each divided by its own surface delta to recover its concentration. For each bubble we use the concentration-gradient ($f$-type) balance of \citet{Hu2021} with the surface delta defined above. The conserved variable is $q_p$, but the diffusive flux uses the gradient of the smoother surface concentration $\Gamma_p$. The transport equation is

\begin{equation}\partial_t q_p+\nabla\cdot(q_p\boldsymbol u)=\nabla\cdot\left[D_s\widehat\delta_p\nabla\Gamma_p+D_p\widehat\delta_p\widehat{\boldsymbol n}_p(\widehat{\boldsymbol n}_p\cdot\nabla\Gamma_p)\right].\end{equation}

Here $\widehat{\boldsymbol n}_p=\nabla\psi_p/|\nabla\psi_p|$. The physical diffusivity along the interface is $D_s=0.012$ in computational units. The additional coefficient $D_p=0.01$ acts only in the normal direction and maintains the concentration profile across the band without increasing diffusion along the bubble. The effective coefficient for normal extension is $D_s+D_p$. With an impermeable wall and periodic ends the equation has no source of surfactant. Stretching an interface redistributes a fixed amount over a greater area. At each face the advective flux of $q_p$ uses centred interpolation. A shared flux limiter bounds the outgoing amount by the donor's available inventory in its fluid volume. No post-update clipping or renormalisation of $q_p$ is applied.

We solve $\partial_t\psi_p+\boldsymbol u\cdot\nabla\psi_p=0$ with a third-order Hamilton--Jacobi weighted essentially non-oscillatory (WENO) scheme and extend the field into the solid for near-wall stencils. Every 20 time steps we reinitialise the distance in 20 pseudo-time iterations. At the start of reinitialisation, in cells carrying label $p$ with $0.1<\phi_p<0.9$, we reset the distance to $\psi_{p,0}=\epsilon\ln[\phi_p/(1-\phi_p)]$, setting values with $|\psi_{p,0}|<0.01\Delta x$ to zero.

A thin ligament can retain both $\phi_p$ and $q_p$ after the local zero contour of $\psi_p$ disappears. Reinitialisation towards a distant contour then reduces $\widehat\delta_p$ and amplifies the concentration reconstructed in (2). In all six constriction runs we therefore limit the growth of the distance in the above band. After each pseudo-time stage we impose $\mathrm{sgn}(\psi_{p,0})\psi_p\leq|\psi_{p,0}|+0.5\Delta x$ in these fluid cells, keeping zero values of $\psi_{p,0}$ fixed. The half-cell allowance corresponds to the distance from a cell centre to a face. This constraint leaves the transported inventory $q_p$ unchanged.

The coverage $\theta_p=\Gamma_p/\Gamma_\infty$ determines each parent's tension. The three constriction cases have $\Gamma_\infty=1$ and initial coverage $\theta_0=0.2$. A regularised Langmuir relation matches the initial tension while varying the slope of the equation of state,

\begin{equation}\sigma_p=\sigma_c\max\{0.05,\,1+\beta\ln(1-\theta_c)\},\qquad \sigma_c=\frac{\sigma_i}{1+\beta\ln(1-\theta_0)}.\label{eq:eos}\end{equation}

Here $\theta_c=\min(1-10^{-12},\max(0,\theta_p))$. The initial Gibbs elasticity $E_0=-\Gamma_0(\partial\sigma/\partial\Gamma)_0=\sigma_c\beta\theta_0/(1-\theta_0)$ gives $E_0/\sigma_i=0.01264$ for $\beta=0.05$ and 0.17319 for $\beta=0.6$. Thus the two assemblies start at the same tension, but the same change in coverage produces a steeper tension response in the high-elasticity case. Appendix A reports where the regularisation is active.

As in the continuum surface force formulation \citep{Brackbill1992}, the curvature force is distributed over the finite thickness of the numerical interface. Here its coefficient depends on the two phases forming each interface. For the normal force set $s_0=0$ and $s_p=\sigma_p$ on each dispersed parent. With $H(a)=3a^2-2a^3$, the two interfacial force densities are

\begin{equation}\begin{aligned}\boldsymbol f_N&=\sum_{p<q}(s_p+s_q)\kappa_{pq}(\phi_p+\phi_q)^2\nabla H(\alpha_{pq}),\\ \boldsymbol f_M&=\sum_{p\ge1}\widehat\delta_p(\boldsymbol I-\widehat{\boldsymbol n}_p\widehat{\boldsymbol n}_p^{\mathsf T})\nabla\sigma_p.\end{aligned}\end{equation}

The curvature $\kappa_{pq}$ is the negative divergence of the normal obtained from the logit of the pair fraction $\alpha_{pq}$. The tangential projection uses the single-bubble normal $\widehat{\boldsymbol n}_p$ from $\psi_p$. At a face, the normal-force weight uses the square of the averaged phase sum times the face difference of $H$. A carrier--bubble interface therefore has tension $\sigma_p$. Where two dispersed parents touch, the pair convention gives $\sigma_p+\sigma_q$. For tangential force the projection is performed separately on each parent's tension gradient, using the face-averaged surface delta.

We denote the low- and high-elasticity cases by W and S, respectively. In a control case S0, we set $\boldsymbol f_M=0$ at high elasticity while retaining surfactant transport and the dependence of $\boldsymbol f_N$ on the evolving tension. We evolve S0 independently, so the changed flow can also alter the bubble shapes, surfactant distributions and normal forces.

\subsection{Momentum transport, wall geometry and pressure}

The mixture density and its flux follow from the phase equations, $\rho=\sum_p\rho_p\phi_p$ and $\boldsymbol m=\rho\boldsymbol u-\sum_p\rho_p\boldsymbol r_p$. Multiplying the same face mass flux by a third-order upwind WENO reconstruction of each velocity component gives the convective momentum flux. For an incompressible Newtonian mixture the equations are

\begin{equation}\begin{aligned}\partial_t(\rho\boldsymbol u)+\nabla\cdot(\boldsymbol u\otimes\boldsymbol m)&=-\nabla p+\nabla\cdot[\mu(\nabla\boldsymbol u+\nabla\boldsymbol u^{\mathsf T})]+\boldsymbol f_N+\boldsymbol f_M+\rho\boldsymbol g,\\ \nabla\cdot\boldsymbol u&=0.\end{aligned}\end{equation}

We use uniform Cartesian meshes of $640\times320$ cells (medium grid, $g=80$) and $976\times488$ cells (fine grid, $g=122$), with $\Delta x=\Delta y$ and $d_0/\Delta x=32$ and 48.8, respectively. The phase-field and surfactant bands each span four cells, so both physical widths decrease with refinement. Pressure, velocity, mixture momentum, phase fractions, level-set fields and surfactant inventories are cell-centred. The normal velocity on each face carries the advective fluxes and defines the divergence in the projection. A fixed signed distance to the wall segments, negative in the fluid, embeds the constriction in the mesh. In the Cartesian cut-cell approach \citep{IngramEtAl2003}, the fluid part of a cell and the open part of each face determine the control volume and flux area. Here the vertex distances are interpolated from the centres. Sampling the interpolant on a $10\times10$ subgrid gives the fluid fraction $v_r$ and ten samples along each face give its opening $a_f$. Wall friction uses an image-point velocity and a no-slip condition.

The face and cell-centred velocities used for advection are held fixed through the three SSP Runge--Kutta transport stages for phase fractions, momentum, surfactant and level-set fields. The viscous and wall terms, body force and interfacial forces follow in that order. Face interfacial accelerations are averaged to the centres. Finally a pressure projection enforces zero net outward volume flux in each fluid cell. The pressure correction to the cell-centred velocity uses the same pressure differences as the face projection (appendix B). We solve the pressure equation by red--black successive over-relaxation. Advection, viscosity, surfactant diffusion, capillarity and phase-field regularisation constrain the time step. The typical time steps in computational units are $7.8125\times10^{-5}$ on the medium grid and $3.3593\times10^{-5}$ on the fine grid. Each run extends to $t=12$ ($\tau=90$), requiring 153601 and 357217 steps, respectively. In all six constriction runs, $\Delta t\max|\nabla_h\cdot\boldsymbol u|\leq10^{-11}$ throughout startup. Appendices A and C give the surfactant, momentum and kinetic-energy balances.

\subsection{Mixture flux, reverse flow and internal motion}

At a given time, integrating the projected streamwise face velocity over the open part of a transverse section gives the signed mixture flux per unit depth. Incompressibility and the impermeable walls make the flux the same at every section at a given time. Its value can change with time as the bubbles deform under the prescribed pressure drop. We use $Q=(Q_{\min}+Q_{\max})/2$, where $Q_{\min}$ and $Q_{\max}$ are the smallest and largest section fluxes at that time. We use $Q^*=Q/(Ud_0)$, positive in the direction of the imposed drive. We identify backflow by $Q^*<0$. An episode starts when the flux crosses zero from positive to negative and ends when forward flow resumes. We integrate over the section before separating forward and reverse flow, so simultaneous opposing streams contribute only through their net flux. For an upper integration limit $0<T\leq90$ and $0\leq\tau\leq T$, we define

\begin{equation}\begin{aligned} A^*(\tau)&=\int_0^\tau Q^*(s)\,\mathrm ds,\qquad V_\pm^*(T)=\int_0^T\max\!\left(\pm Q^*(s),0\right)\,\mathrm ds,\\ V_{\rm net}^*(T)&=V_+^*(T)-V_-^*(T)=A^*(T),\qquad R(T)=100\frac{V_-^*(T)}{V_+^*(T)}.\end{aligned}\end{equation}

Transport is expressed as an area (volume per unit depth) scaled by $d_0^2$. The net area $A^*(\tau)$ includes both phases and counts repeat passages through the periodic channel. It increases during forward flow and decreases during backflow. The two non-negative integrals $V_+^*$ and $V_-^*$ give the areas transported downstream and upstream, respectively, through time $T$. The final comparison uses $T=90$. We report their difference $V_{\rm net}^*$ and express the ratio $R$ of upstream to downstream transport as a percentage. For a target area $a^*$ reached during the record, the first arrival time is $\tau_{\rm hit}(a^*)=\min\{\tau:A^*(\tau)\ge a^*\}$. We denote the arrival times for $a^*=6.25$ and 12.50 by $\tau_1$ and $\tau_2$. We interpolate $Q^*$ linearly between records and split the integral at each zero crossing. Integrating the interpolant gives a quadratic in time on each interval, from which we obtain the first arrival time.

To distinguish through-flow from motion within a section, we form the mass-weighted axial mean $\bar u(x)=\sum_{j\in x}m_j u_{x,j}/\sum_{j\in x}m_j$, where $m_j=\rho_jv_{r,j}\Delta x\Delta y$ is the fluid mass per unit depth in cell $j$. The deviation $\boldsymbol u'_j=\boldsymbol u_j-\bar u(x_j)\boldsymbol e_x$ includes the transverse motion and the departure of the axial velocity from its section mean. Since $\sum_{j\in x}m_j(u_{x,j}-\bar u(x))=0$ at each $x$, the cross term in the kinetic energy vanishes, giving

\begin{equation}K=\tfrac12\sum_j m_j|\boldsymbol u_j|^2=K_{\rm mean}+K_{\rm dev},\qquad K_{\rm mean}=\tfrac12\sum_j m_j\bar u(x_j)^2,\qquad K_{\rm dev}=\tfrac12\sum_j m_j|\boldsymbol u'_j|^2.\end{equation}

We use the same velocity decomposition to evaluate the work of the normal and tangential interfacial stresses on each component of motion.

\FloatBarrier

\section{Verification of interfacial transport and coupling}

The tests in sections 3.1--3.3 and the single-drop comparison in appendix A examine transport and interfacial forces without the distance constraint of section 2.3. Section 3.4 isolates the effect of this constraint on concentration reconstruction at fixed $q_p$.

\subsection{Separate surfactant inventories on two deforming neighbours}

Two deforming bubbles can carry different surface concentrations even when their numerical interface bands overlap. We first place a coated bubble beside a clean one in shear and measure any surfactant that appears on the initially clean bubble. A second pair carries unequal nonzero coatings, allowing the concentration profiles on both deforming bubbles to be compared under grid refinement. Two circles of radius $R=0.2$ are placed in a $12R\times8R$ periodic Couette channel, with a vertical centre offset $R$ and an initial surface separation $R/8$. The walls impose shear rate $\dot\gamma=1$. Both fluids have density 1 and viscosity 0.1. We take $\sigma_{\rm clean}=0.08$, $\beta=0.3$ and $D_s=D_p=0.004$, giving $Re_R=0.4$, $Ca_{\rm clean}=0.25$ and $Pe_R=\dot\gamma R^2/D_s=10$. The upper and lower bubbles start with coverages $(0.1,0.3)$ in one pair and $(0,0.2)$ in the other. Each pair is followed to strain $s=\dot\gamma t=0.5$ at 16, 32 and 48 cells per radius. The phase and transport widths are both $4\Delta x$, so the initial gap spans two, four and six cells, respectively.

\begin{figure}[tbp]
\centering
\includegraphics[width=.98\linewidth]{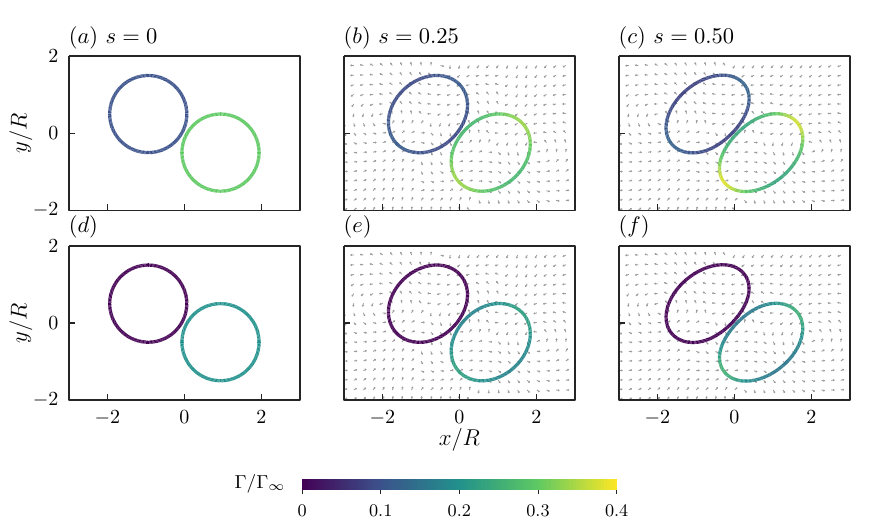}
\caption{Deformation and surfactant redistribution in a close pair at 48 cells per radius. Coordinates are relative to the channel centre. Columns give shear strains $s=0$, 0.25 and 0.5. Initial upper and lower coverages are $(0.1,0.3)$ in (a--c) and $(0,0.2)$ in (d--f). The colour of each half-phase contour gives its local coverage on the same scale throughout. Equal-length arrows indicate the direction of velocity relative to the imposed linear Couette profile.}\label{fig:4}
\end{figure}

Both bubbles elongate in shear and the surfactant redistributes along the coated surfaces (figure~\ref{fig:4}). At the final strain on the finest grid, both transport weights exceed 1\% of their planar peak in 268 cells for initial coverages $(0.1,0.3)$ and in 274 cells for $(0,0.2)$. The initially clean bubble retains zero surfactant at every recorded time on all three grids. Across the six runs, the surfactant inventory of each coated bubble differs from its initial value by at most $1.68\times10^{-10}$ in relative terms.

\begin{figure}[tbp]
\centering
\includegraphics[width=.98\linewidth]{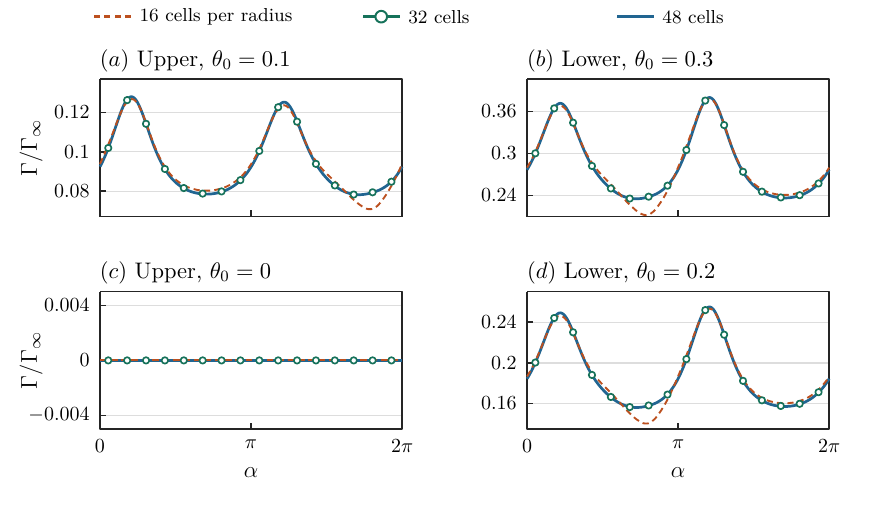}
\caption{Coverage around each bubble at $s=0.5$ for three grid spacings. The angle $\alpha$ is measured counterclockwise from the positive streamwise axis about each bubble's centroid. Rows correspond to the two initial coverage pairs in figure~\ref{fig:4}. Columns distinguish the upper and lower bubbles. Markers identify the intermediate grid where the curves coincide. The ordinate is scaled separately in each panel.}\label{fig:pairProfile}
\end{figure}

Figure~\ref{fig:pairProfile} compares the final profiles at 256 common angles. Between 16 and 32 cells per radius, the relative $L_2$ differences in coverage on the three coated bubbles are 2.58--2.66\%. Between 32 and 48 they are 0.1643\% and 0.1154\% on the upper and lower bubbles of the first pair, and 0.1395\% on the lower bubble of the second. For each bubble we compute $D=(l-b)/(l+b)$ from the principal axes of the phase-weighted second moments. Refinement reduces the largest grid-to-grid difference in $D$ from 0.00661 to 0.00072. The root-mean-square difference in contour position at the finer two resolutions is 0.064--0.071\% of $R$. In the pair with one clean bubble, the final gap on the coarsest grid is $0.024R$, less than one grid spacing.

Changing the labels or the storage assigned to the two bubbles has little effect on the solution. At 32 cells per radius the largest change in surface concentration in $0.1<\phi_p<0.9$ is $1.63\times10^{-11}$ (table~\ref{tab:2}).

\begin{table}[tbp]\centering
\caption{Effect of bubble labelling and storage at $s=0.5$ for initial coverages $(0.1,0.3)$ and 32 cells per radius. We compare each bubble with the same bubble in the reference calculation using local tracking. The concentration difference is measured in $0.1<\phi_p<0.9$. The last column gives the larger of the two relative $L_2$ differences in $q_p$.}\label{tab:2}
\vspace{2pt}\small
\begin{tabular}{lccc}\toprule
Change & $\max|\Delta u_k|$ & $\max|\Delta\Gamma_p|$ & $L_2(q_p)$\\\midrule
Bubble labels exchanged & 0 & 0 & 0\\
Storage layers exchanged & $3.89\times 10^{-15}$ & $6.22\times 10^{-15}$ & $9.89\times 10^{-15}$\\
One layer per bubble & $1.99\times 10^{-12}$ & $1.63\times 10^{-11}$ & $1.08\times 10^{-9}$\\
\bottomrule\end{tabular}\end{table}

A second test isolates the tangential force at the facing surfaces. We place two stationary circles of radius $R$ a distance $0.025R$ apart at their closest points. The target tensions, normalised by the clean value, are $0.80+0.06\sin\theta$ on the left circle and $0.80$ on the right, with $\theta$ measured from the positive horizontal axis about each centre. We prescribe the corresponding surfactant inventories using the inverse Langmuir relation and evaluate the interfacial forces once using the same discrete operators as in the flow solver. The left interface thus has a known tangential stress proportional to $\cos\theta$, while the right interface has zero tangential stress. In the region sampled by both interface bands, the relative $L_1$ error in the left bubble's tangential force density was 0.739\%, 0.449\% and 0.148\% at 20, 40 and 80 cells per radius. On the finest grid the residual force density on the uniform-tension side was $1.51\times10^{-6}$ of the reference magnitude obtained by prescribing the same tension variation on that side. Appendix A defines the reference and the sampling region.

\subsection{Surfactant conservation as 100 bubbles share storage layers}

\begin{figure}[tbp]
\centering
\includegraphics[width=.98\linewidth]{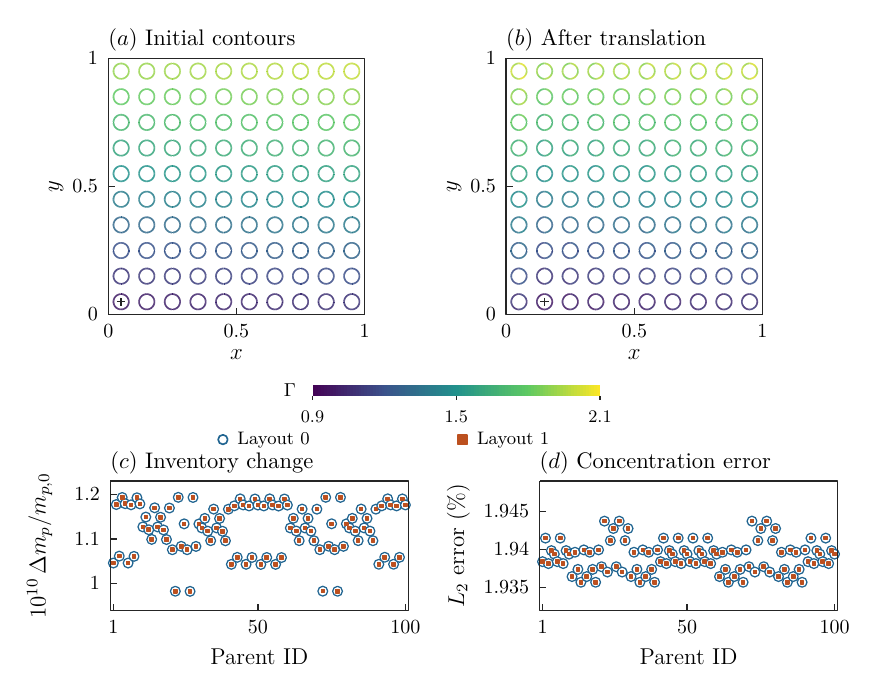}
\caption{Passive translation of 100 labelled circles with two cyclic assignments of the storage layers. (a,b) Numerical contours initially and at $t=0.4$, coloured by interfacial concentration on a common scale. The cross follows the centre of bubble 1. (c) Signed change in inventory divided by the initial inventory of the same circle. (d) Relative $L_2$ concentration error against each circle's exact uniform value at 128 angular locations. Symbols for the two assignments overlap.}\label{fig:2}
\end{figure}

In a unit periodic square, 100 circles of radius 0.03 translate a distance of 0.10 at speed 0.25. Giving circle $p$ a different concentration, $1+0.01(p-1)$, makes transfer to a neighbouring circle detectable (figure~\ref{fig:2}). We use $256^2$ cells and only 20 dispersed storage layers plus one carrier layer, with reassignment every five steps. We use $D_s=0$, $D_p=0.001$ and flux-limited centred advection. For each circle we integrate $q_p$ over cells carrying its identifier. The total includes all cells, even those outside the labelled bands. For two cyclic layer assignments, the largest final relative inventory error was $1.19\times10^{-10}$ for a single circle and $3.00\times10^{-13}$ in total. The relative $L_2$ error in the surface concentration was 1.939\%. Thus the 20 dispersed layers retain the separate inventories of all 100 translating circles.

\subsection{Analytical checks of surface transport and interfacial force}

The first four tests in table~\ref{tab:1} use a circle of radius $R=0.2$ in a periodic unit square. We prescribe unit speed for translation and unit angular velocity for rotation. We set $D_s=0$ for pure translation and $D_s=0.01$ for the three diffusion tests. All four use $D_p=0.01$ and centred advection without flux limiting. For the initial profile $2-\cos\alpha$, the solution is $\Gamma(\alpha,t)=2-\exp(-D_s t/R^2)\cos(\alpha-\Omega t)$, where $\alpha$ is measured about the moving centre and $\Omega$ is the angular velocity. Translation alone preserves the profile. Diffusion attenuates its amplitude on a stationary, translating or rotating circle (table~\ref{tab:1}). With four cells across the phase interface, six across the surfactant band and a time step of $10^{-4}$, refinement from $64^2$ to $128^2$ reduces the four relative $L_2$ errors at $t=0.1$ to about one third of their previous values.

\begin{table}[tbp]\centering
\caption{Relative errors (\%) in prescribed surface transport and in coupled interfacial stress tests. The first four rows use the surface concentration $L_2$ norm. The last four compare pressure jumps, planar tangential traction ($L_2$), and the normalised resultant on a circle.}\label{tab:1}
\vspace{2pt}\small
\begin{tabular}{lccc}\toprule
Observable & $32^2$ & $64^2$ & $128^2$\\\midrule
Translation & 1.2522 & 0.7449 & 0.2346\\
Stationary diffusion & 0.2049 & 0.0724 & 0.0226\\
Translation and diffusion & 1.0361 & 0.4536 & 0.1483\\
Rotation and diffusion & 0.2487 & 0.1098 & 0.0371\\
Clean pressure jump & 4.4293 & 1.0526 & 0.2562\\
Covered pressure jump & 4.4674 & 1.0594 & 0.2577\\
Planar traction & 0.17517 & 0.04345 & 0.01118\\
Circular resultant & 3.24884 & 0.12108 & 0.02440\\
\bottomrule\end{tabular}\end{table}

The last four rows of table~\ref{tab:1} test the interfacial forces with $\sigma_c=1$ and $\beta=0.3$. For a stationary circle of radius $R=0.2$ with uniform coverage $\theta=0$ or $0.4$, we compare the pressure jump at $t=0.02$ with $\sigma/R$. The error is about 0.26\% on the $128^2$ grid for both a clean and a uniformly coated circle. On a flat interface with $\theta=0.4+0.1\sin(2\pi x)$, the tangential force integrated across the interface should equal the derivative of tension along it. Its relative $L_2$ error falls from 0.17517\% to 0.01118\% over the three grids. On a circle with $\theta=0.4+0.1\cos\alpha$, the integrated normal and tangential forces cancel. The residual axial force, normalised by the magnitude of the reference axial normal force, falls from 3.24884\% to 0.02440\%. Appendix A compares the coupled response of one deforming drop with our earlier two-phase calculation.

\subsection{Effect of the distance constraint on concentration reconstruction}

We isolate one reinitialisation of 20 iterations on a $96\times96$ patch at each of the two grid spacings used in the channel. We initialise $\phi_p=\widehat\phi_p$ and $q_p=0.2\widehat\delta_p$ from the prescribed distance field and hold both fixed. For a plane and for a circle of radius 0.2 the distance fields with and without the constraint coincide throughout the central $78\times78$ cells.

To represent a remnant of a thin ligament with no local zero contour, we prescribe a ridge, $\psi_p/\Delta x=-|Y|-0.04$, or an isolated peak, $\psi_p/\Delta x=-\sqrt{X^2+Y^2}-0.04$. Here $X$ and $Y$ are coordinates in grid spacings relative to a point displaced by $(0.21,0.18)\Delta x$ from a cell centre. At both spacings the peak concentrations in $0.4<\phi_p<0.6$ are approximately 498 and 542 for the ridge and peak, respectively, without the constraint. Limiting the distance growth gives 0.224 and 0.229, respectively, by retaining the local surface delta in (2).

\FloatBarrier

\FloatBarrier
\section{Foam motion and transport through the throat}

\subsection{Collective deformation and local upstream motion}

\begin{figure}[H]\centering
\includegraphics[width=.98\linewidth]{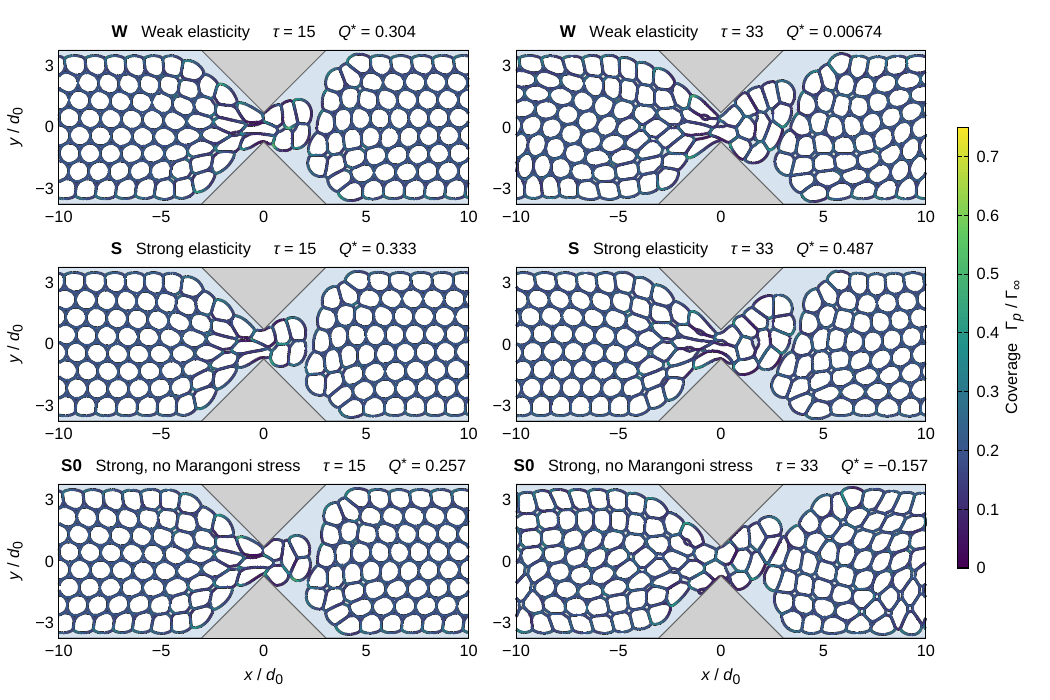}
\caption{Foam in one channel period on the medium grid. The rows show weak elasticity (W), strong elasticity (S) and strong elasticity without Marangoni stress (S0). The two columns show $\tau=15$ and 33. Colour on each $\phi_p=0.5$ contour gives the local coverage $\Gamma_p/\Gamma_\infty$. White regions lie inside the bubbles, pale blue denotes the surrounding liquid and grey denotes the walls. The drive acts to the right.}\label{fig:5}
\end{figure}

Several bubbles enter the throat abreast even though its width is only $1.43d_0$ (figure~\ref{fig:5}). Liquid initially occupies 20\% of the open channel area. In the straight sections, rounded corners leave pockets of liquid between neighbouring bubbles. As the bubbles converge on the throat, their sides flatten against one another and the intervening liquid films, or lamellae, lie nearly parallel to the flow near the throat. At $\tau=15$ the narrow, elongated bubbles in the throat connect a fan of converging rows upstream to a much wider group just downstream. The liquid space opens up along the diverging walls.

\begin{figure}[H]\centering
\includegraphics[width=.98\linewidth]{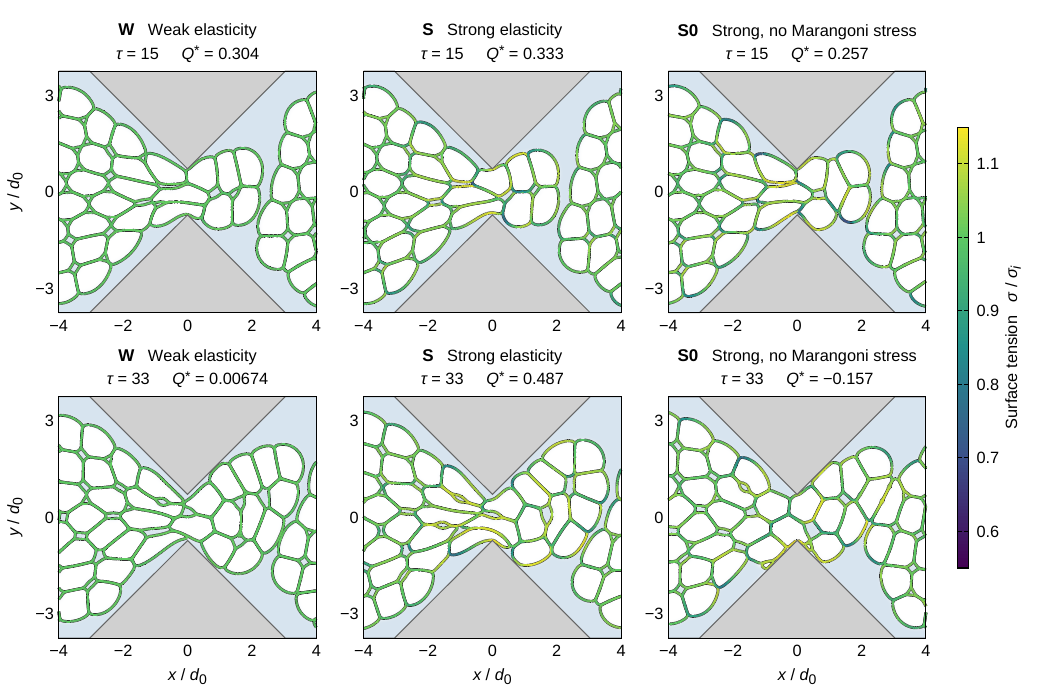}
\caption{Surface tension near the throat on the medium grid. Columns show W, S and S0 at $\tau=15$ (top) and 33 (bottom). The colour of each contour segment gives the average of $\sigma_p/\sigma_i$ at its endpoints on $\phi_p=0.5$. The same scale is used for all panels. The headings give the signed mixture flux.}\label{fig:6}
\end{figure}

The three bubble arrangements are still similar at $\tau=15$. At $\tau=33$ the films in the throat remain nearly streamwise in S, whereas several interfaces cut obliquely across the opening in S0 (figure~\ref{fig:6}). The tension varies little along the elongated bubbles in W. In S and S0 patches of high and low tension are visible even on the same bubble. At the initial coverage, the slope magnitude $|\mathrm d\sigma/\mathrm d\theta|$ in these two cases is 13.7 times that in W by (4). Both cases therefore respond strongly to local stretching and compression through the normal stress. Of the two high-elasticity cases, only S includes the associated tangential stress.

\begin{figure}[H]\centering
\includegraphics[width=.98\linewidth]{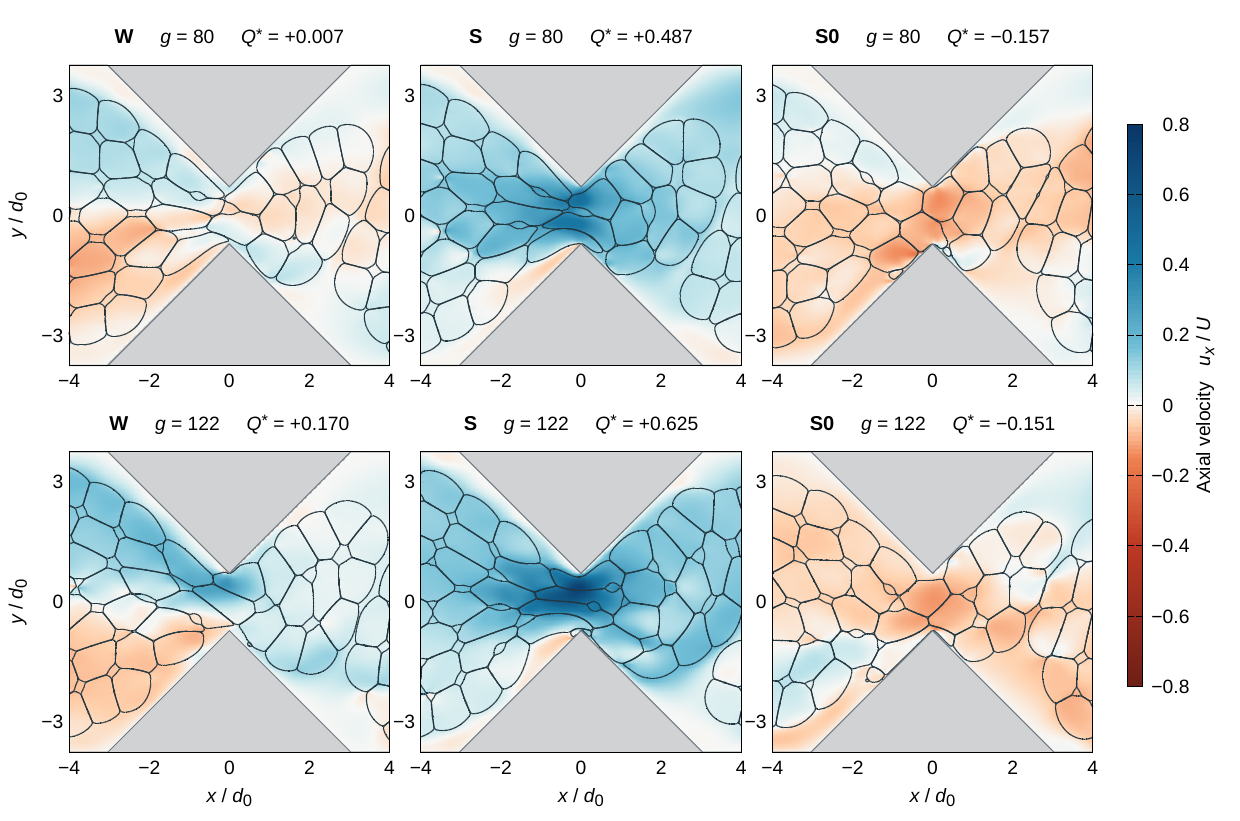}
\caption{Axial velocity and bubble outlines at $\tau\simeq33$. Blue indicates downstream motion and red upstream motion. The upper and lower rows show the medium and fine grids at $\tau=33.0000$ and 32.9994. The columns show W, S and S0. Each heading gives the flux across the whole section. Here and below $g=80$ and 122 denote 32 and 48.8 cells per nominal diameter.}\label{fig:7}
\end{figure}

The bubble outlines alone do not reveal whether the mixture is advancing or retreating. In W at $\tau\simeq33$, fluid approaches the throat above the centreline and moves away from it below the centreline on the upstream side (figure~\ref{fig:7}). On the medium grid these opposing streams almost balance, leaving a small positive flux of 0.007. On the fine grid the net flux is still appreciable at 0.170. In S a broad stream runs downstream through the throat on both grids. In S0 the central stream runs upstream and the section flux is negative on both grids. Only the last of these three states constitutes backflow.

\subsection{Delivery time depends on the target volume}

\begin{figure}[H]\centering
\includegraphics[width=.98\linewidth]{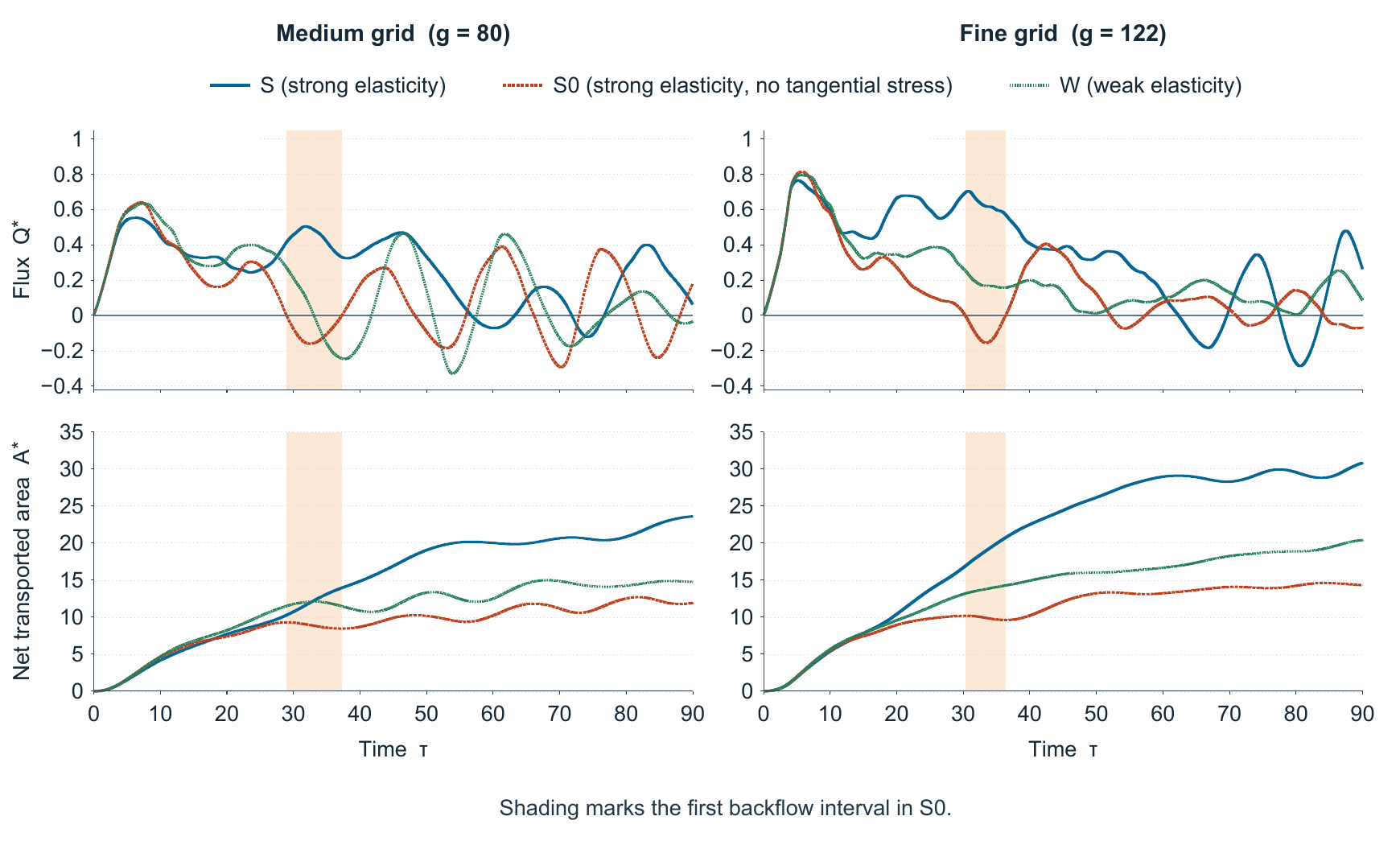}
\caption{Mixture flux $Q^*$ and net area $A^*$ from rest under the same pressure drop. The slope of each lower curve equals the flux directly above it. Shading marks the first interval of negative flux in S0. W and S include Marangoni stress at low and high elasticity, respectively.}\label{fig:8}
\end{figure}

The first peak in flux is higher in W than in S on both grids (figure~\ref{fig:8}). W therefore accumulates an early lead. To compare delivery times, we follow the net area $A^*$ until it first reaches each of two levels, 6.25 and 12.50. These correspond to areas of 1 and 2 in the computational coordinates. S takes 16.0\% longer than W to reach the first level on the medium grid and 5.1\% longer on the fine grid. At twice the target area, S arrives 29.0\% and 17.6\% earlier, respectively (table~\ref{tab:3}).

\begin{table}[H]\centering
\caption{First arrival at net areas 6.25 and 12.50 and the start and end of the first backflow episode. A dash indicates that no reversal occurred through $\tau=90$.}\label{tab:3}
\small
\begin{tabular}{lrrrrr}\toprule
Grid & Case & $\tau_1$ & $\tau_2$ & First reversal & Recovery\\
\midrule
Medium & W & 13.37 & 47.38 & 33.08 & 41.72\\
Medium & S & 15.52 & 33.63 & 56.74 & 63.24\\
Medium & S0 & 14.27 & 79.87 & 28.97 & 37.27\\
\addlinespace[3pt]
Fine & W & 11.06 & 28.04 & -- & --\\
Fine & S & 11.63 & 23.10 & 62.34 & 69.62\\
Fine & S0 & 11.38 & 46.29 & 30.29 & 36.36\\
\bottomrule\end{tabular}
\end{table}

The medium grid illustrates how a small change in the target can produce a large delay. Increasing the target by just 2.1\%, from 12.00 to 12.25, shifts the arrival time in W from 31.45 to 46.83, compared with 32.60 to 33.11 in S. W reverses just short of 12.50 at $\tau=33.08$ and returns 1.40 units of area before forward flow resumes at $\tau=41.72$. S reaches 12.50 while W is moving backwards. On the fine grid W never reverses during the observation period. S still overtakes W because its flux stays higher for much of the approach to the second target. Backflow in W thus amplifies the difference in arrival times on the medium grid, but the order also changes during uninterrupted forward flow.

\begin{figure}[H]\centering
\includegraphics[width=.98\linewidth]{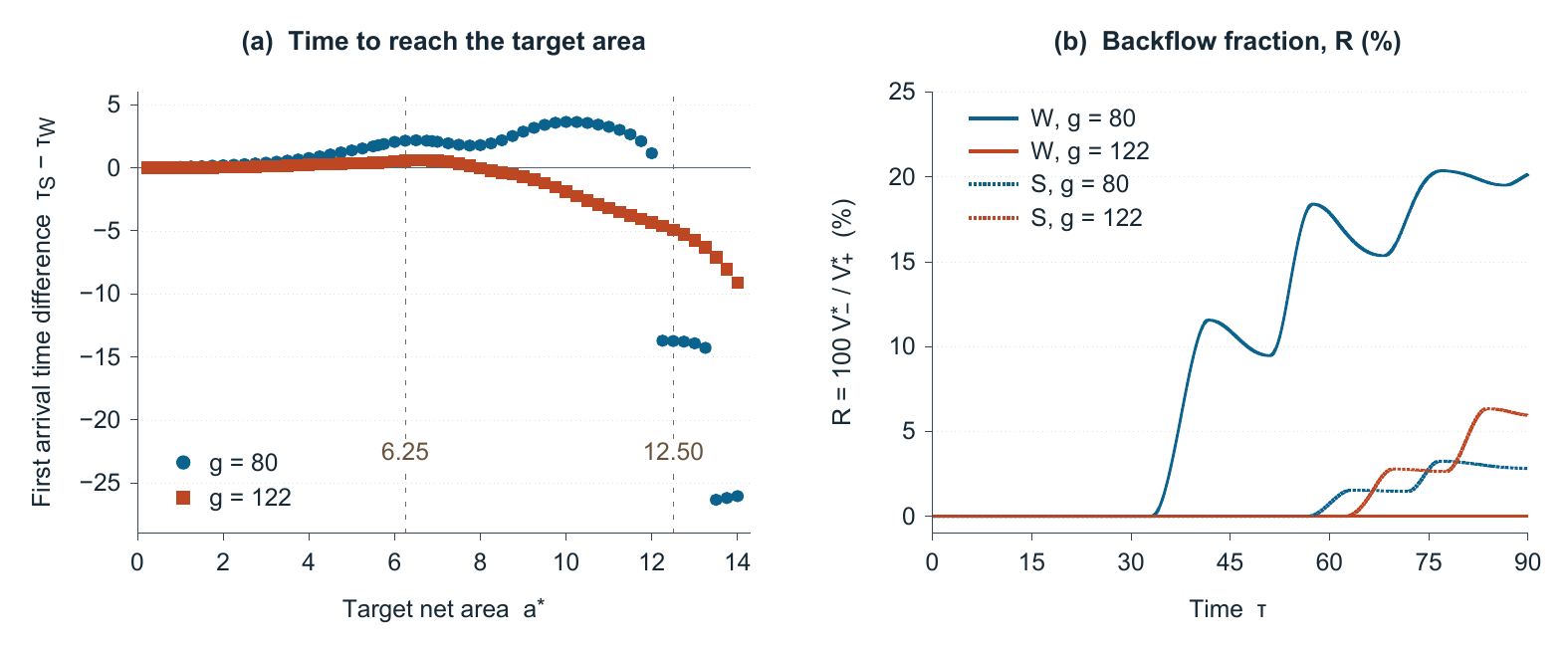}
\caption{(a) First arrival time in S minus that in W for each target area $a^*$. Positive values mean later arrival in S. The dotted vertical lines mark 6.25 and 12.50. Each point is obtained from one pair of histories at the indicated resolution. (b) Backflow fraction $R=100 V_-^*/V_+^*$, where $V_-^*$ and $V_+^*$ are the cumulative reverse and forward areas, respectively. Solid curves show W and dashed curves S.}\label{fig:9}
\end{figure}

At the intermediate target 11.25, S arrives 3.00 time units later than W on the medium grid and 3.51 earlier on the fine grid (figure~\ref{fig:9}a). Both grids give the same ordering at the two specified targets, but the target at which the ordering changes depends on resolution.

\subsection{Marangoni stress delays the first reversal}

\begin{figure}[H]\centering
\includegraphics[width=.98\linewidth]{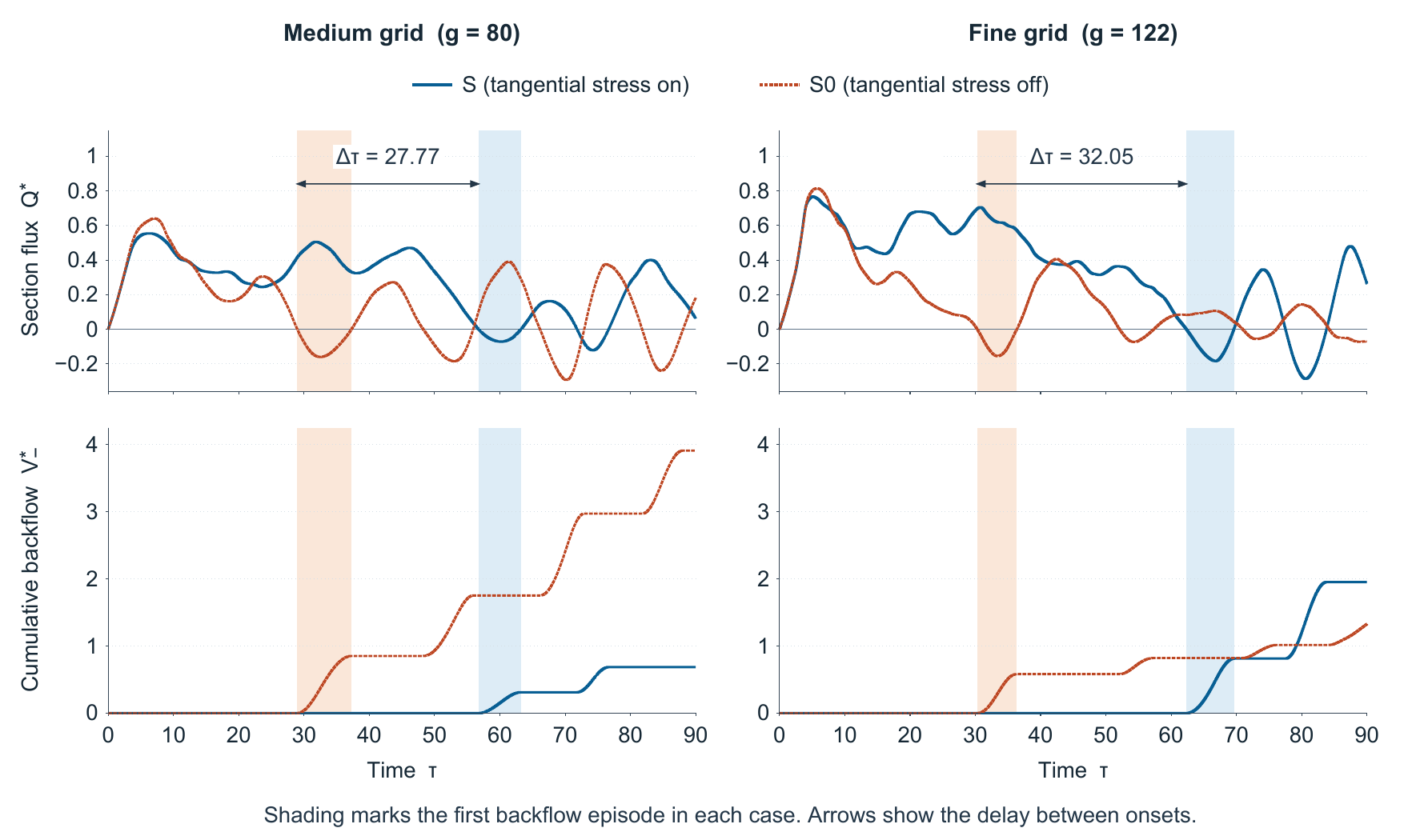}
\caption{First reversal at $\beta=0.60$. The solid curves show S and the dashed curves S0. The arrows span the time between the two onsets. Shading marks the first backflow episode of each case. The increase in $V_-^*$ across each rising segment is the area returned upstream during that episode.}\label{fig:10}
\end{figure}

At high elasticity, Marangoni stress approximately doubles the time to first backflow. The onset shifts from 28.97 in S0 to 56.74 in S on the medium grid and from 30.29 to 62.34 on the fine grid (figure~\ref{fig:10}). In both calculations the surfactant moves with the bubbles and alters the normal capillary stress. The difference is that the flow also responds to tangential tension gradients in S.

To compare the two flows at the same stage of startup, we use the first backflow interval of S0 on each grid. During this entire interval S continues to transport fluid downstream. On the medium grid S gains 3.68 units of net area while S0 loses 0.85. On the fine grid S gains 3.85 while S0 loses 0.58. The opposite directions visible near the throat in figure~\ref{fig:7} thus persist in the section flux for the full episode.

\FloatBarrier
\section{Motion within the foam and the onset of backflow}

\subsection{Motion relative to the section mean}

\begin{figure}[H]\centering
\includegraphics[width=.98\linewidth]{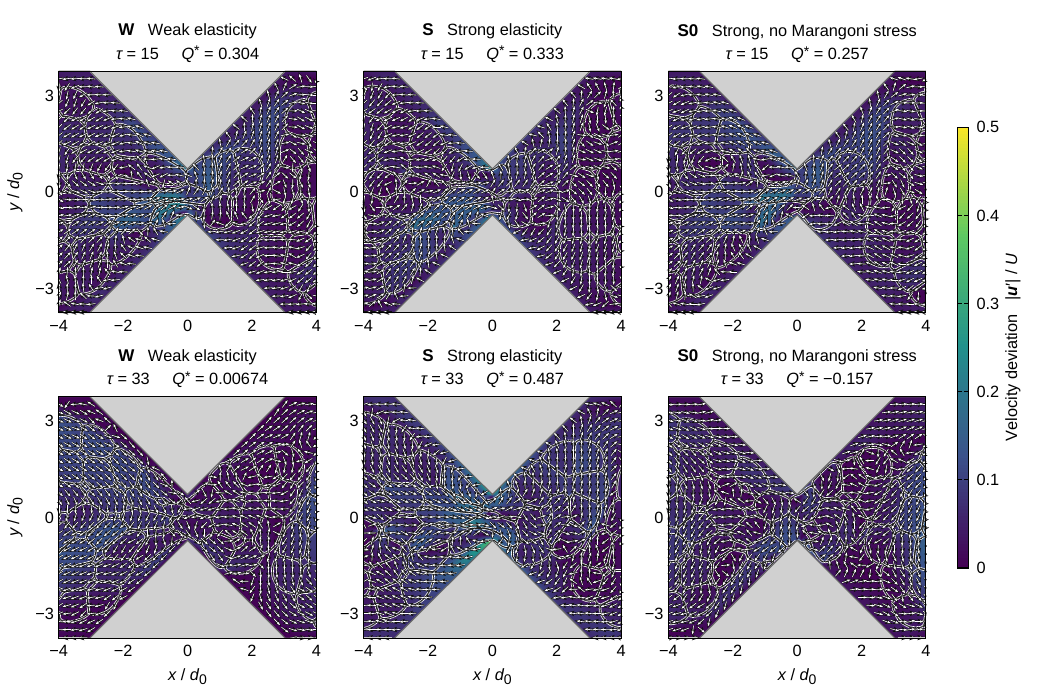}
\caption{Motion relative to the local section mean on the medium grid. Colour gives $|\boldsymbol u-\bar u(x)\boldsymbol e_x|/U$. Arrows of fixed length show its direction. Columns show W, S and S0 at $\tau=15$ (top) and 33 (bottom). The outlines locate the bubbles.}\label{fig:11}
\end{figure}

A small section flux can coexist with substantial motion within the foam. Subtracting the mean axial velocity at each section reveals where the fluid moves across the channel or faster or slower than the local mean (figure~\ref{fig:11}). At $\tau=33$ in S the largest deviations in the region shown lie near the converging and diverging walls. In S0 appreciable deviations also extend into the wide sections on either side of the throat. The fast downstream flow seen in S in figure~\ref{fig:7} largely disappears on subtraction. Over the whole channel at $\tau\simeq33$, the section-mean motion accounts for 65.6\% and 63.3\% of the kinetic energy in S on the medium and fine grids, compared with 3.6\% and 2.6\% in S0.

\begin{figure}[H]\centering
\includegraphics[width=.98\linewidth]{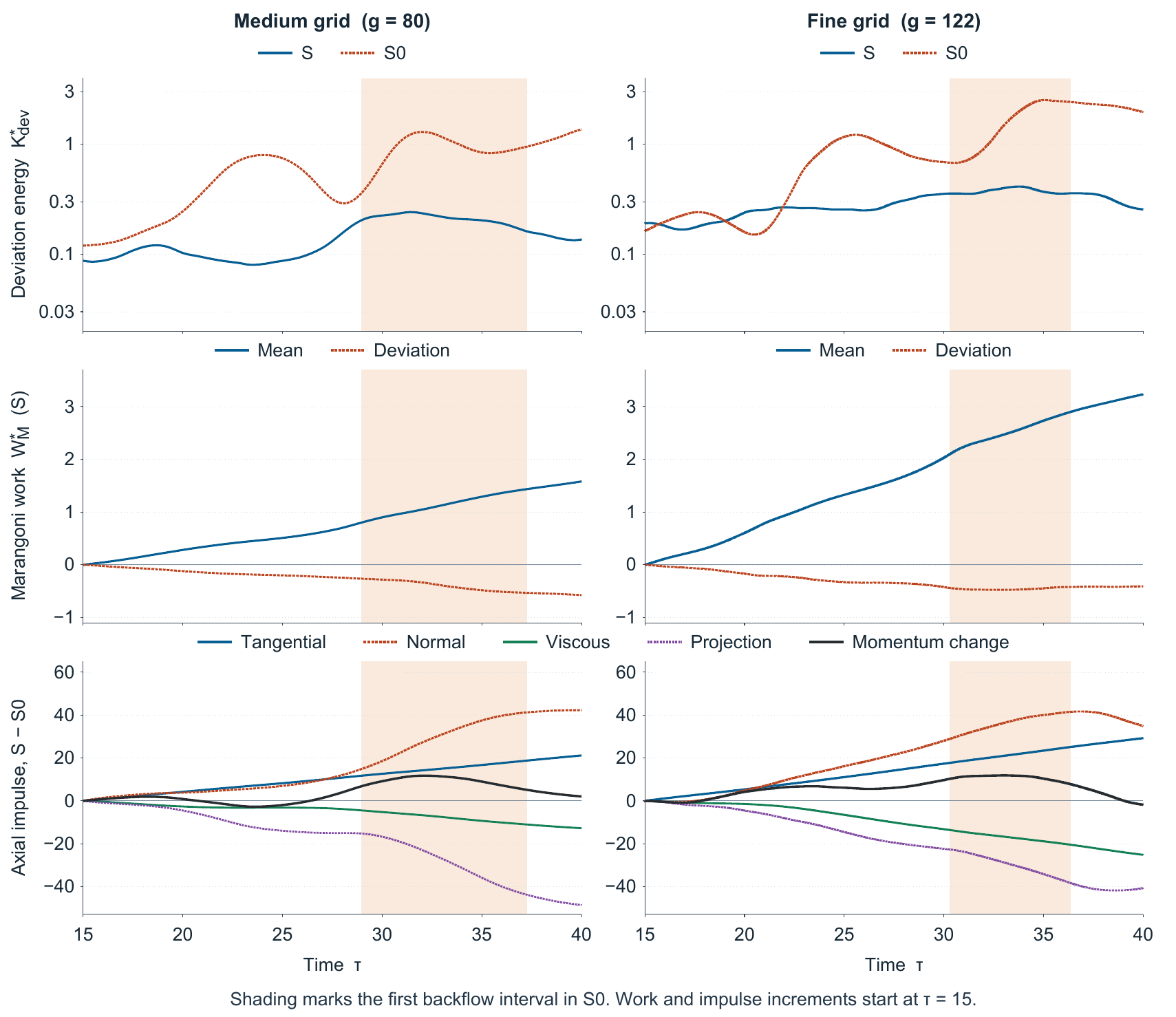}
\caption{Motion and forcing at high elasticity. Top, kinetic energy of deviations from the section mean in S and S0 on a logarithmic scale. Middle, cumulative Marangoni work on the mean and deviation velocities in S. Bottom, differences between S and S0 in axial impulses and in the change of axial momentum. Work and impulses start at $\tau=15$. Shading spans the first backflow interval of S0.}\label{fig:12}
\end{figure}

We integrate the kinetic energy of these deviations over the entire channel using (8). During the first backflow episode of S0, $K_{\rm dev}^*$ remains lower in S throughout the interval on both grids (figure~\ref{fig:12}, top). Its time average is 0.212 in S and 0.939 in S0 on the medium grid, and 0.376 and 1.644 on the fine grid. Relative to S0 the reductions are 77.4\% and 77.1\%. Thus a larger forward flux in S accompanies less motion relative to the section mean. The contrast develops during startup. At $\tau=15$ on the fine grid, for example, $K_{\rm dev}^*$ is still slightly higher in S than in S0.

\subsection{Work of Marangoni stress on the two components of motion}

To identify how interfacial stresses act on the two motions, we evaluate their power just before applying the interfacial forces. For the acceleration $\boldsymbol a_{b,j}$ due to normal ($b=N$) or tangential ($b=M$) forcing at cell $j$, we write $P_b=P_{{\rm mean},b}+P_{{\rm dev},b}$ and integrate each contribution in time,

\begin{equation}P_{{\rm mean},b}=\sum_j m_j\bar u(x_j)a_{b,x,j},\qquad P_{{\rm dev},b}=\sum_j m_j\boldsymbol u'_j\cdot\boldsymbol a_{b,j},\qquad W_b=\sum_n\Delta t_n P_b^n.\end{equation}

We start the work integral at $\tau=15$, when all cases are moving forward and the bubbles in the throat still have similar shapes (figure~\ref{fig:6}). Between this time and the onset of backflow in S0, Marangoni stress in S does positive work on the mean flow and negative work on the deviations on both grids (table~\ref{tab:4}). This combination favours downstream transport while opposing motion relative to the section mean. The two contributions would be indistinguishable in the total work alone.

\begin{table}[H]\centering
\caption{Work of Marangoni stress in S on mean and deviation velocities, followed by axial impulse differences (S minus S0) and the corresponding difference in momentum change. The interval extends from $\tau=15$ to the first reversal in S0. Work is scaled by $\rho_0 U^2 d_0^2$ and impulse by $\rho_0 U d_0^2$. The transport and drive differences vanish to the precision shown.}\label{tab:4}
\small\setlength{\tabcolsep}{4pt}
\begin{tabular}{lrrrrrrr}\toprule
Grid & Mean work & Dev. work & Normal & Tangential & Viscous & Projection & Momentum\\
\midrule
Medium & 0.801 & $-0.263$ & 14.826 & 11.704 & $-4.479$ & $-15.260$ & 6.791\\
Fine & 2.097 & $-0.439$ & 28.854 & 17.682 & $-13.614$ & $-22.683$ & 10.238\\
\bottomrule\end{tabular}
\end{table}

During the first backflow interval of S0, the deviation work in S is $-0.268$ on the medium grid and $+0.018$ on the fine grid. The lower deviation energy in S on both grids therefore persists even when the net work on the deviations is slightly positive. The energy at any instant reflects the previous evolution of the flow and the other terms in its energy balance (appendix C).

\subsection{Axial momentum before the first reversal in S0}

From $\tau=15$ to the onset of backflow in S0, the axial momentum of the mixture increased in S but decreased in S0. The changes in S and S0 were $+1.65$ and $-5.14$ on the medium grid and $+5.02$ and $-5.22$ on the fine grid, respectively. The imposed drive contributed equally to both cases.

Although the two calculations differed only in whether they included tangential stress, the difference in normal impulse exceeded that in tangential impulse on both grids (table~\ref{tab:4}). The same normal stress law acted on different bubble shapes and surface tension distributions (figure~\ref{fig:6}). The combined normal and tangential impulse was larger in S by 26.53 on the medium grid and 46.54 on the fine grid. Viscosity and the pressure projection step, including its boundary treatment, offset 19.74 and 36.30 of these differences, respectively. The resulting differences in axial momentum change were 6.79 and 10.24 (figure~\ref{fig:12}, bottom).

In S, the combined normal and tangential impulse was 65\% of the driving impulse on the medium grid and 135\% on the fine grid. The discrete momentum budget (appendix C) does not distinguish wall effects from the effects of discretising the interfacial forces.

\FloatBarrier
\section{Forward transport and the amount returned upstream}

\subsection{Net transport over a fixed time}

By $\tau=90$, S has transported the largest net area on both grids, followed by W and then S0 (table~\ref{tab:5}). Relative to W, the gain in S is 60.0\% on the medium grid and 51.0\% on the fine grid. The ordering already holds at $\tau=45$, 60 and 75. The separation of the two contributions in (7) shows how the gain accumulates.

\begin{table}[H]\centering
\caption{Transport through $\tau=90$. The forward and reverse areas are non-negative magnitudes. The last two columns give the total duration of backflow and the mean magnitude of the flux during backflow. The dash indicates that the flux never became negative.}\label{tab:5}
\small\setlength{\tabcolsep}{4pt}
\begin{tabular}{lrrrrrrr}\toprule
Grid & Case & $V_+^*$ & $V_-^*$ & $A^*(90)$ & $R$ (\%) & Duration & Mean $|Q^*|$\\
\midrule
Medium & W & 18.480 & 3.725 & 14.756 & 20.15 & 27.35 & 0.136\\
Medium & S & 24.291 & 0.686 & 23.605 & 2.82 & 11.34 & 0.060\\
Medium & S0 & 15.855 & 3.909 & 11.946 & 24.65 & 29.02 & 0.135\\
\addlinespace[3pt]
Fine & W & 20.405 & 0.000 & 20.405 & 0.00 & 0.00 & --\\
Fine & S & 32.770 & 1.951 & 30.819 & 5.95 & 13.57 & 0.144\\
Fine & S0 & 15.633 & 1.326 & 14.306 & 8.48 & 22.27 & 0.060\\
\bottomrule\end{tabular}
\end{table}

\begin{figure}[H]\centering
\includegraphics[width=.98\linewidth]{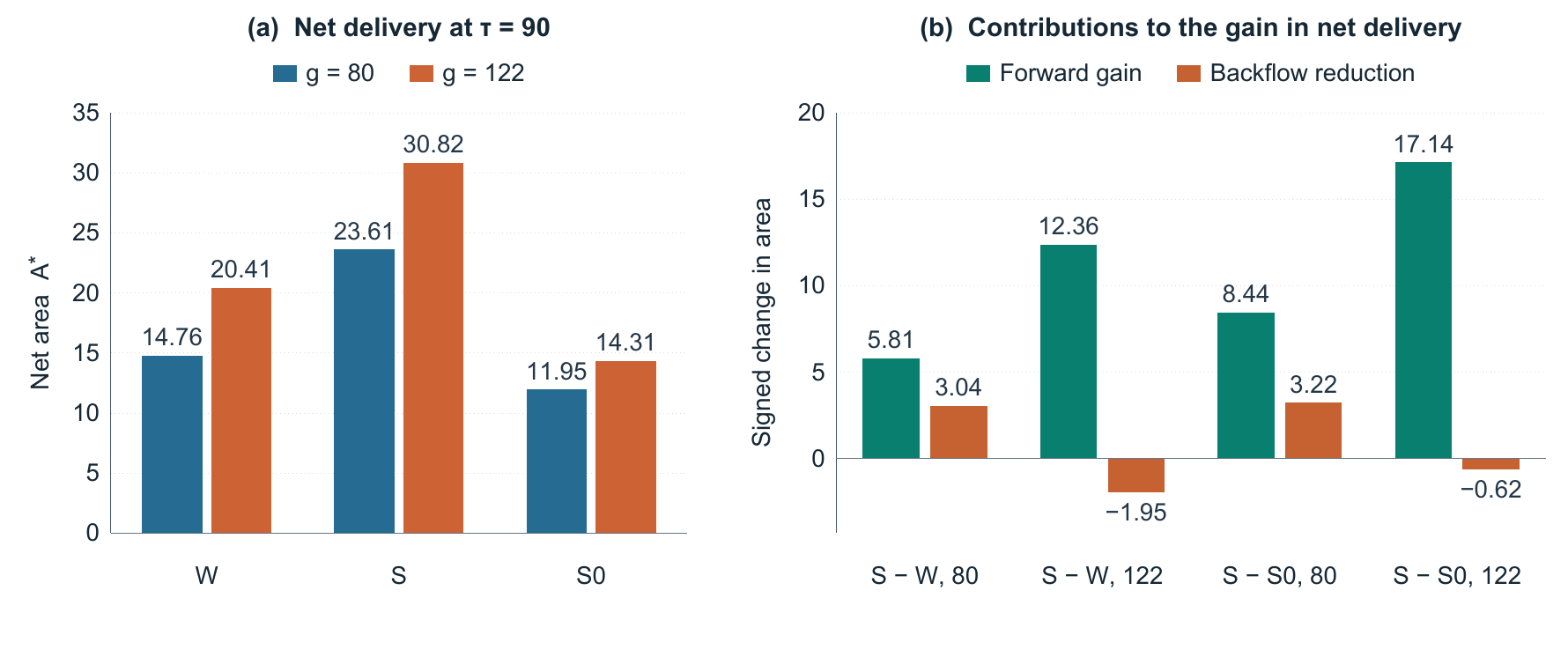}
\caption{Transport at $\tau=90$. (a) Net area on the two grids. (b) Contributions of increased forward transport and reduced backflow to the gain in S over W or S0. The two bars in each pair sum to the net gain. A negative orange bar indicates more area returned in S. The numbers 80 and 122 identify the grids.}\label{fig:13}
\end{figure}

For any comparison case C, the gain in S is the sum of the forward gain $V_{+,{\rm S}}^*-V_{+,{\rm C}}^*$ and the reduction in backflow $V_{-,{\rm C}}^*-V_{-,{\rm S}}^*$ (figure~\ref{fig:13}). On the medium grid, S gains 5.81 over W in forward transport and saves another 3.04 in backflow. On the fine grid, W has no backflow. S gains 12.36 in forward transport and returns 1.95, leaving a net gain of 10.41. In both comparisons with W and S0, more forward transport contributes to the gain on both grids. The contribution from reduced backflow changes sign in each comparison.

The larger forward area has different origins on the two grids. On the medium grid, S flows forward for 78.66 time units compared with 62.65 in W, and the mean flux during forward flow rises slightly from 0.295 to 0.309. On the fine grid, S flows forward for only 76.43 time units compared with 90 in W, but its mean forward flux is 0.429 compared with 0.227. The stronger forward flow in S more than offsets the time lost to reversal.

\subsection{A later reversal can return more fluid}

On the fine grid, S had two backflow episodes totalling 13.57 time units. By $\tau=90$, S0 had spent 22.27 time units in backflow over four episodes, the last of which was still in progress. The mean magnitude of $Q^*$ during backflow was 0.144 in S and 0.060 in S0. The larger reverse flux more than compensates for the shorter duration.

In S the first episode returns 0.81 units of area. The second, from $\tau=77.52$ to 83.81, returns another 1.14 (figure~\ref{fig:10}). This second episode takes the total above that of S0. S returns 1.95 in all, compared with 1.33 in S0, yet the fraction returned is smaller in S (5.95\% versus 8.48\%). The denominator, forward area, more than doubles from 15.63 to 32.77. As figure~\ref{fig:9}b also illustrates, the fraction can fall during forward flow even when the accumulated reverse area remains unchanged.

\subsection{Implications for pressure-driven displacement}

Measurements of bubble deformation and pressure loss in a constriction \citep{BadveBarigou2020} and predictions of apparent foam viscosity \citep{MaEtAl2026} characterise the resistance to flow. In a concentrated emulsion moving through a periodic array of spheres, interfacial contamination reduced the mean migration speed of the drops \citep{ZinchenkoEtAl2022}. Here the observable is the signed flux of both phases during startup. At the same driving pressure, the foam with the smaller initial peak in flux can deliver more of the mixture within a given time. For a short displacement the first peak matters, whereas for a larger displacement the duration and strength of subsequent forward and reverse flows determine when the target is reached.

Both grids capture the change of ordering between the two specified targets and the delay of first backflow in S relative to S0. They differ substantially in some arrival times, in the absolute deviation energy and even in the occurrence of backflow in W. Refinement changes the physical widths of the diffuse interfaces and the time step along with the cell size. These comparisons identify which features persist for the single packing considered here. The two-dimensional model with matched fluid properties and distinct, non-coalescing bubble labels describes collective passage through the throat. Predictions of film drainage, rupture or a critical condition for bubble breakup would require separate tests of the film dynamics.

\FloatBarrier
\section{Conclusions}

We tracked the surfactant distribution on each of the 130 bubbles initially present in a constricted channel, keeping the distributions on opposite sides of a liquid film distinct. Under the same pressure drop and at the same initial surface tension, increasing surface elasticity increased the time to displace a net area of $6.25d_0^2$ but reduced the time to displace twice that area. On the fine grid, the more elastic foam overtook the less elastic foam while both were still flowing forward.

At high elasticity, Marangoni stress approximately doubled the time to first backflow. From $\tau=15$ to the onset of backflow in the control without tangential forcing, Marangoni stress did positive work on the section-mean flow and negative work on velocity deviations from it. Throughout the control's first backflow episode, the flow with Marangoni stress remained forward. The kinetic energy of these deviations, averaged over that interval, was about 77\% lower than in the control on both grids.

By $\tau=90$ the foam with higher elasticity had transported 60\% more net area on the medium grid and 51\% more on the fine grid than the foam with lower elasticity. Increased forward transport contributed to the gain on both grids. At fixed high elasticity on the fine grid, Marangoni stress delayed the onset of backflow but increased the area returned from 1.33 to 1.95 because the mean magnitude of the reverse flux was greater. On that grid, despite a lower initial peak flux and two backflow episodes, the more elastic foam delivered more fluid than the less elastic foam, which flowed forward throughout.

\FloatBarrier\appendix\numberwithin{equation}{section}\numberwithin{figure}{section}\renewcommand{\thefigure}{\Alph{section}.\arabic{figure}}\renewcommand{\theequation}{\Alph{section}.\arabic{equation}}

\section{Surfactant conservation, tension reconstruction and single-drop deformation}

Across the six constriction runs, the maximum relative changes in total surfactant, surfactant per parent and volume per parent were below $1.61\times10^{-11}$, $9.64\times10^{-8}$ and $2.16\times10^{-10}$, respectively. The sum of the phase fractions differed from unity by less than $9.66\times10^{-9}$. At $\tau=90$, the 130 initial bubble labels corresponded to 131, 132 and 133 connected components in W, S and S0 on the medium grid and to 131, 135 and 134 on the fine grid. Components sharing a label contribute to the same surfactant inventory.

We examined the reconstructed coverage separately from the integrated balances. At the recorded times $\theta_p$ stayed below unity in $0.4<\phi_p<0.6$. Where $\widehat\delta_p$ was at least half its nominal peak, six records contained values above unity, with a maximum of 1.012. In the wider band $0.1<\phi_p<0.9$, division by a small regularised delta amplified isolated values of $\theta_p$ up to $2.24\times10^6$ in S0 on the fine grid. The integrated excess $\sum_p\int\max(q_p-\Gamma_\infty(\widehat\delta_p+\alpha_\delta),0)\,\mathrm dA$ was at most 0.272\% of the total inventory. The fraction of interfacial weight at the tension floor in (4) reached 0.0321\% using the transport delta and 1.122\% using the phase-field delta.

We evaluated the forces on 18 fixed configurations at $\tau\simeq15$, 33 and 90. Raising the lower limit of tension from 5\% to 10\% of the clean value changed the integrated axial interfacial force by at most 0.49\% of the driving force. In a separate test, we set the tension to $\sigma_i$ wherever $\theta_p>1$ and re-evaluated the axial interfacial force at fixed geometry and surfactant concentration. At the two earlier times, the largest absolute change was 3.95\% of the driving force (W, medium grid, $\tau\simeq33$). At $\tau=90$, the largest change was 8.09\% of the driving force (S0, fine grid).

For the two-circle force test in section 3.1 we set $R=\sigma_c=\rho=\Gamma_\infty=1$, $\beta=0.3$ and $\widehat\epsilon=\epsilon=\Delta x$. With $r_p$ measured from centre $p$, we initialise $\psi_p=R-r_p$ and extend the prescribed tension along each radius. We reconstruct concentration and tension from $q_p=\widehat\delta_p\Gamma_p$ using (2) and (4). For a target tension $\bar\sigma+A\sin\theta$, the finite-width reference force density at a grid face is $\widehat\delta(R-r_p)(A\cos\theta/r_p)\boldsymbol e_\theta$, where $\boldsymbol e_\theta$ points counterclockwise. We compare the Cartesian component normal to each grid face with the same component of this reference, summing absolute differences over faces whose centres lie within $2\Delta x$ of both circular interfaces. The relative error uses the sum of absolute reference components on those faces. For the uniform-tension circle ($A=0$), we scale the residual by the reference for $A=0.06$ on that circle. Over the broader arc facing the neighbour (within $45^\circ$ of the line of centres and $2\Delta x$ of the left circle), the relative $L_1$ error was 1.17\% at 80 cells per radius. At the same resolution, the integrated vertical component of the tangential force on the left circle was 0.1884952, compared with the sharp-interface value $\pi A=0.1884956$.

\begin{figure}[tbp]
\centering
\includegraphics[width=.87\linewidth]{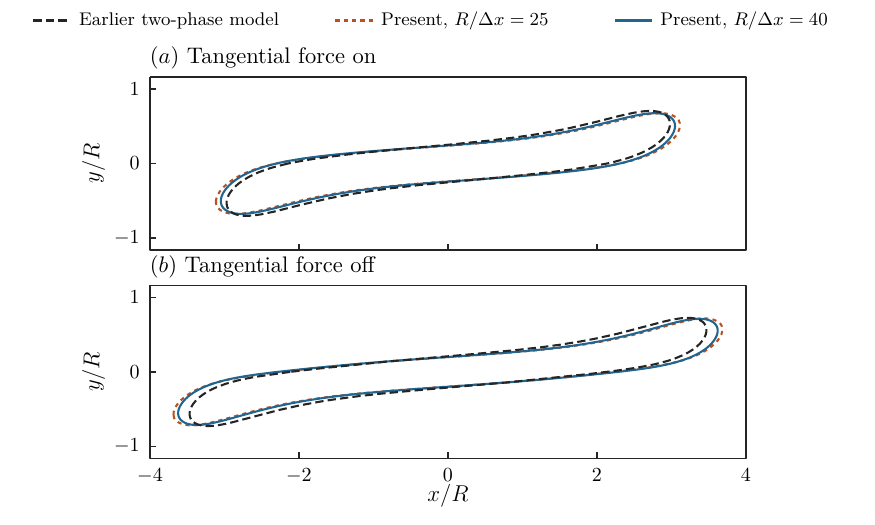}
\caption{Drop contours in simple shear at strain 8 with tangential traction (a) retained and (b) suppressed. Black dashed curves show contours digitised from our earlier two-phase study \citep{YamashitaEtAl2026}. The coloured curves show the present $N$-phase calculations on two meshes. Lengths are normalised by the initial drop radius $R$.}\label{fig:3}
\end{figure}

The single-drop limit provides a comparison with our earlier two-phase calculation \citep{YamashitaEtAl2026}. Both calculations place an initially circular, uniformly coated drop of radius $R$ in a $12R\times4R$ Couette channel with streamwise periodicity and equal phase densities and viscosities. Figure~\ref{fig:3} compares contours at shear strain $\dot\gamma t=8$ for $Re_R=1$, $Ca_{\rm clean}=0.5$, $Pe_R=10$, $\theta_0=0.5$ and $\beta=0.3$. The earlier grid had 50 cells per initial radius. Here we use 25 and 40. The normal capillary force in the earlier model uses $\nabla\phi$. For a single drop the present force uses $\nabla H(\phi)$ with $H(\phi)=3\phi^2-2\phi^3$. Across a planar interface, both $\phi$ and $H(\phi)$ change from 0 to 1, giving different force profiles with the same integrated weight.

For each contour we calculate $D=(l-b)/(l+b)$, where $l$ and $b$ are the major and minor axis lengths of the equivalent ellipse obtained from the second moments of the enclosed area about its centroid. At 25 cells per radius, $D$ is 0.843 with tangential traction and 0.885 without it. At 40 cells the corresponding values are 0.837 and 0.881. Applying the same measure to the digitised contours from the earlier calculation gives 0.831 and 0.874. Including the Marangoni stress therefore reduces $D$ by 0.0441 on the finer grid, compared with 0.0422 for the earlier contours. The two models give similar changes in elongation under the specified shear.

\FloatBarrier

\section{Pressure projection in cut cells and axial wall reaction}

For a cell $c$ let $a_-,a_+$ be the openings of its two faces normal to coordinate $k$, and let $-,+$ index its neighbours. The cell-centred pressure acceleration is

\begin{equation}a_{p,k}=\frac{1}{v_r\Delta x_k}\left[a_-\frac{p_--p_c}{\rho_-+\rho_c}+a_+\frac{p_c-p_+}{\rho_c+\rho_+}\right].\end{equation}

The face projection and (B.1) use the same pressure differences and face densities. A uniform offset in $p$ leaves the acceleration unchanged. For a full cell at constant density, (B.1) reduces to the centred difference approximation to $-\rho^{-1}\partial_k p$. The smallest non-zero fluid fraction $v_r$ in the constricted channel is 0.32 on both grids.

For an open face $f$ between cells $l$ and $r$, the mass-weighted contributions from (B.1) have coefficients $\rho_l/(\rho_l+\rho_r)$ and $\rho_r/(\rho_l+\rho_r)$. Their sum is unity. Pairing the periodic end faces and collecting the pressure terms by cell gives the force per unit depth

\begin{equation}F_{p,x}=\Delta y\sum_{f\perp x}a_f(p_l-p_r)=\Delta y\sum_c p_c(a_{+,c}-a_{-,c}).\end{equation}

Here $p_c$ is the periodic pressure, and $a_{+,c}$ and $a_{-,c}$ are the open fractions of the right and left faces. In the straight sections the two openings are equal. The weight $a_{+,c}-a_{-,c}$ is negative in the contraction and positive in the expansion. Equation (B.2) thus gives the axial pressure reaction exerted by the inclined walls on the fluid.

\FloatBarrier

\section{Discrete momentum and kinetic energy balances}

We calculate the impulses of transport, viscosity, driving and projection from the changes in axial momentum across the respective updates. The projection step includes boundary treatment, whereas (B.2) gives the contribution of the periodic pressure alone. For each interfacial force $b=N,M$ we accumulate the impulse $\Delta t\sum_jm_j a_{b,x,j}$ over all steps using the cell-centred axial acceleration. The largest absolute residual in the cumulative axial momentum balance across the six constriction runs was below $1.60\times10^{-13}$ in computational units.

For velocities sampled immediately before forcing, a finite acceleration step satisfies

\begin{equation}\Delta K_{\rm surf}=\Delta t(P_N+P_M)+\tfrac12\Delta t^2\sum_j m_j|\boldsymbol a_{N,j}+\boldsymbol a_{M,j}|^2.\end{equation}

The quadratic term contains the cross term $2\boldsymbol a_{N,j}\cdot\boldsymbol a_{M,j}$ within the squared norm. We integrate the linear terms to obtain the work on the section-mean flow and on the deviations. Including the quadratic term in the kinetic-energy balance and summing the changes over all split stages gives an absolute residual below $4.36\times10^{-14}$ in computational units in all six runs.

\FloatBarrier\section*{CRediT authorship contribution statement}

Shintaro Matsushita: Conceptualization, Data curation, Formal analysis, Funding acquisition, Investigation, Methodology, Software, Validation, Visualization, Writing -- original draft, Writing -- review and editing. Tetsuya Suekane: Funding acquisition, Supervision, Writing -- review and editing.

\FloatBarrier\section*{Declaration of competing interest}

The authors declare that they have no known financial interests or personal relationships that could have influenced the work reported in this paper.

\FloatBarrier\section*{Data availability}

Dataset S1 contains the initial bubble positions, case parameters, arrival times, backflow episodes, cumulative transport, interfacial work, axial impulses and numerical checks for all six constriction simulations. Further simulation data, settings and post-processing scripts are available from the corresponding author upon reasonable request.

\FloatBarrier\section*{Acknowledgements}

We thank Shu Yamashita for developing the original code coupling the $N$-phase method with surfactant transport. This work was supported by JSPS KAKENHI Grant Numbers JP22H03770, JP22K14178, JP25K07582 and JP26K21957 and by the Japan Science and Technology Agency through the ASPIRE programme (grant number JPMJAP2407). The funding agencies had no role in the design of the study, data collection, analysis or interpretation, manuscript preparation, or the decision to submit the paper.

\FloatBarrier\section*{Declaration of generative AI and AI-assisted technologies in the manuscript preparation process}

The authors used OpenAI Codex to help organise the initial manuscript, translate and revise the English text, and prepare scripts for processing and plotting the numerical results. The authors reviewed and edited the manuscript and take responsibility for its content.

\bibliographystyle{elsarticle-harv}

\bibliography{references}

\end{document}